\documentclass[acmsmall,nonacm,screen]{acmart}

\usepackage{booktabs}
\usepackage{array}
\usepackage{subcaption}
\usepackage{xspace}

\newcommand{\Tres}{T_{\mathrm{res}}}
\newcommand{\Vall}{V_{\mathrm{all}}}
\newcommand{\Vres}{V_{\mathrm{res}}}
\newcommand{\addr}[1]{\texttt{#1}}
\newcommand{\repourl}{\url{https://github.com/rischanlab/rwa-lens/tree/main}}
\newcommand{\siteurl}{\url{https://rischanlab.github.io/rwa-lens/}}

\begin{document}

\title{rwa-lens: Web Provenance and Reader Verification for Address Roles in Tokenized Real-World Asset Analytics}

\author{Rischan Mafrur}
\authornote{Corresponding author.}
\email{rischan.mafrur@ubd.edu.bn}
\affiliation{%
  \department{School of Business and Economics}
  \institution{Universiti Brunei Darussalam}
  \city{Bandar Seri Begawan}
  \country{Brunei Darussalam}}

\author{Muhammad Syafrudin}
\authornote{Corresponding author.}
\affiliation{%
  \department{Department of AI$\cdot$SW}
  \institution{Kookmin University}
  \city{Seoul}
  \country{South Korea}}

\author{Emre Atay Tümer}
\affiliation{%
  \department{Department of Computer Engineering}
  \institution{Antalya Bilim University}
  \city{Antalya}
  \country{Türkiye}}

\renewcommand{\shortauthors}{Mafrur, Syafrudin and Tümer}

\begin{abstract}
On-chain measurements of tokenized real-world assets, such as tokenized Treasury funds, depend on knowing which addresses belong to the issuer. That knowledge does not come from the chain. It comes from Web pages: the issuer's list of contracts, a block explorer's name tag, or an archived copy of a page that has since changed. Analyses cite such a page once, at the date someone looked at it, and the reader has no way to see what the page said during the months being measured or to recompute the published figures. We study this gap for a public panel of 16 tokens. We define an evidence record for every address role, with its Web source, its kind and the months for which Internet Archive captures attest it, and we collect the live and archived history of the four issuer pages behind the panel's 15 documented issuer roles: 97 distinct archived versions between February 2024 and November 2026. The pages change during the measurement window. Circle's documented USYC tellers changed twice, Ondo's current OUSG contracts first appear in June 2025, and the archive attests only 14 of the 43 asset-months in which issuer roles carry volume. The figures depend on this evidence unevenly: for August 2026, dropping one issuer role with no recorded source doubles one fund's residual turnover, from 43.9 to 89.7 percent of supply. We release rwa-lens, an open visualization tool that joins every figure to its classification rule, its Transfer events and the Web evidence for each role, and lets any reader download the event files and recompute every category count, volume and turnover in the browser. For all 15 measured tokens the recomputation matches the published panel exactly.
\end{abstract}


\maketitle

% ===========================================================================
\section{Introduction}

Tokenized real-world assets (RWAs) put claims on Treasury bills, money-market fund shares, gold and private credit on public blockchains~\cite{bis2024,luo2026sok}. Their transfers are public, so researchers, journalists and supervisors increasingly measure these markets from the chain: how much a token moves, who holds it, whether it trades~\cite{mafrur2026}. Every such measurement needs to know which addresses belong to the issuer. A transfer into a fund's redemption contract is administration, a transfer between two investors may be a trade, and the event log records both in the same way. The chain does not say which address is which.

That knowledge lives on the Web. Issuers publish lists of their contracts on documentation pages~\cite{ondoaddresses,circleusyc,superstate,midasregistry}. Block explorers attach name tags to addresses~\cite{etherscanlabels}. When a page changes, earlier versions survive only where a Web archive happened to capture them~\cite{rfc7089}. A measurement pipeline turns these pages into an issuer list, usually with a comment and an access date, and the list then decides how every event is classified. The reader of the resulting figure sees the number. The page that justified each role, what that page said during the measured months, and whether the figure can be reproduced stay out of view.

This is a Web problem in two senses. First, the evidence is subject to the same decay that affects citations in scholarship and law, where a large share of cited URLs no longer resolve or point to changed content~\cite{klein2014,jones2016,zittrain2014}. A contract list is a small, frequently edited page, and the version an analyst reads in November may not be the version that was valid in January. Second, the figures themselves are published on the Web, in papers and dashboards, without the data and code a reader would need to check them~\cite{wilkinson2016}.

We study both sides on a concrete case: the public panel of the rwa-liquidity pipeline~\cite{rwaliquidity}, which measures 16 Ethereum RWA tokens over nine months, December 2025 to August 2026, and the 27 address roles it relies on. A companion paper studies how the pipeline's classification rules shape turnover and proposes visual views for them~\cite{mafrur2027icbda}. Here we take the rules as given and ask about the evidence behind them and the means to check them.

\begin{description}
\item[RQ1] Where does the evidence for RWA address roles live on the Web, and how much does it change over the period a measurement covers?
\item[RQ2] How much of a published liquidity figure depends on each kind of Web evidence?
\item[RQ3] Can a visualization tool let any reader trace a figure to its rule, its on-chain events and its Web sources, and recompute it without trusting the authors?
\end{description}

Our contributions are as follows.
\begin{itemize}
\item An \emph{evidence record} for address roles that stores the kind of Web source, its live and archived URLs, the date of each check, and the months for which Internet Archive captures attest the role (Section~\ref{sec:model}).
\item A measurement of the Web evidence behind the panel: a live check of every source on 30 November 2026, the complete capture history of the four issuer pages since January 2024, and the attestation of each issuer role month by month (Section~\ref{sec:rq1}).
\item An \emph{evidence-policy} analysis that reclassifies every Transfer event of the 15 measured tokens for August 2026 under issuer lists of increasing strictness (Section~\ref{sec:rq2}).
\item rwa-lens, an open visualization tool that joins every figure to its events and evidence and recomputes the figures in the reader's browser, with an evaluation of its reproducibility (Sections~\ref{sec:system} and~\ref{sec:eval}).
\end{itemize}

% ===========================================================================
\section{Background and Related Work}
\label{sec:related}

\subsection{Measuring tokenized assets on chain}

An ERC-20 token logs every movement as a \texttt{Transfer} event with a sender, a receiver and an amount~\cite{erc20}. By convention a creation is a transfer from the zero address, and common implementations log a destruction as a transfer to it~\cite{ozerc20}. For RWA tokens the issuer creates and destroys units as investors subscribe and redeem, often through its own contracts. Studies of security tokens and tokenized real estate report thin secondary markets~\cite{lambert2022,kreppmeier2023,swinkels2023}, and a panel study of tokenized funds found that recorded transfer volume says little about trading once creation and destruction are set aside~\cite{mafrur2026}. Luo et al.\ dissect the contracts of tokenized Treasury products and infer address roles from contract code and behaviour~\cite{luo2026}. Inference of this kind is useful where no documentation exists. Our concern is the opposite case, where documentation exists, changes, and is cited without a date range.

The rwa-liquidity pipeline~\cite{rwaliquidity} assigns each event from sender $s$ to receiver $r$ one category. With $B$ the zero address and the conventional dead address, and $I_a$ the issuer addresses of asset $a$, the event is \emph{unresolved} if $s,r\in B$; otherwise \emph{creation} if $s\in B$, \emph{destruction} if $r\in B$, \emph{issuer-linked} if $s$ or $r$ is in $I_a$, and \emph{residual} otherwise. Residual turnover $\Tres=\Vres/S$, residual volume over closing supply, is the closest the logs come to transfers between investors. Pools such as lending markets and wrappers are listed separately and excluded from holder concentration; they do not change any category. The issuer list $I_a$ is therefore the only Web-derived input to the turnover figures, and the subject of this paper.

\subsection{Address labels}

Block explorers publish name tags for addresses, such as ``Usual: Treasury'' or ``Balancer: Vault'', and group them in a label cloud~\cite{etherscanlabels}. A tag is a third-party assertion: it carries no source, no date and no history visible to the reader. Research on entity attribution in cryptocurrencies uses such tags as ground truth or as seeds for clustering, and the visual analytics systems for blockchains reviewed in~\cite{tovanich2021,mafrur2025blockchain} display them as fact~\cite{kinkeldey2022,yue2019}. Issuer documentation pages are stronger evidence because the issuer stands behind them, but they are also edited without notice, and deprecated contracts move to a ``legacy'' section or disappear.

\subsection{Reference rot and Web archives}

Klein et al.\ found that one in five scholarly articles that cite Web resources suffers from reference rot~\cite{klein2014}, and Jones et al.\ that three out of four such references lead to content that has changed since it was cited~\cite{jones2016}. Zittrain et al.\ report similar decay in legal citations and propose that authors archive what they cite~\cite{zittrain2014}. The Memento protocol gives time-based access to earlier states of a resource~\cite{rfc7089}, and the Internet Archive's CDX API lists every capture of a URL with its time and a digest of its content~\cite{iacdx}. We use these tools for a narrower purpose: to establish when a contract list said what a measurement assumes it said.

\subsection{Provenance and reader verification}

The W3C PROV model describes how an entity was derived, by which activity and on whose authority~\cite{provo}. In visualization, provenance usually means the history of an analyst's interaction~\cite{ragan2016}; here it means the derivation of a classification input from a dated Web source. Explorable multiverse analyses let a reader see how a result changes under alternative analytic choices~\cite{steegen2016,dragicevic2019,liu2021boba}, and the FAIR principles ask that data be findable, accessible, interoperable and reusable~\cite{wilkinson2016}. rwa-lens applies these ideas to a single measure: the alternative choices are evidence policies for the issuer list, and the reader can rerun the computation on the published files.

% ===========================================================================
\section{An Evidence Record for Address Roles}
\label{sec:model}

Each address that a rule treats differently from an ordinary holder has one role per asset: \emph{issuer} or \emph{pool} (intermediary). The pipeline keeps its justification for each address as a comment in a configuration file. We replace the comment with a record of 14 fields (Table~\ref{tab:record}), one per (asset, address, role). Three of the fields carry the provenance that a comment cannot.

\begin{table}[t]
\caption{Fields of the evidence record. One record per asset, address and role.}
\label{tab:record}
\small
\begin{tabular}{@{}>{\raggedright\arraybackslash}p{0.30\textwidth}>{\raggedright\arraybackslash}p{0.66\textwidth}@{}}
\toprule
Field & Content \\
\midrule
\texttt{chain}, \texttt{token\_contract}, \texttt{token\_symbol} & The asset. \\
\texttt{role\_address}, \texttt{claimed\_role}, \texttt{label} & The address, its role (issuer or intermediary) and the name the source gives it. \\
\texttt{evidence\_type} & The kind of source: \emph{official\_issuer} (the issuer's current page), \emph{official\_issuer\_deprecated} (the issuer's page, in a section marked deprecated), \emph{official\_issuer\_archived} (only an archived copy of the issuer's page lists it), \emph{explorer\_label}, \emph{scenario\_defined} (synthetic data) or \emph{not\_known}. \\
\texttt{primary\_url}, \texttt{archived\_url} & The source and, where one exists, an Internet Archive capture of it. \\
\texttt{accessed\_at}, \texttt{verification\_status} & When the source was last checked and what the check found, for example \emph{verified\_current\_page} or \emph{verified\_archived\_page\_live\_blocked}. \\
\texttt{valid\_from}, \texttt{valid\_to} & Validity dates stated by the source, such as a deprecation date; \emph{unknown} otherwise. \\
\texttt{notes} & What the source says, in words. \\
\bottomrule
\end{tabular}
\end{table}

The evidence type orders sources by who stands behind them, and the verification status records what a check found, so that a reader can tell an issuer page that was read from one that was merely cited. The record maps onto PROV~\cite{provo}: the role is an entity derived from a Web resource version (\texttt{primary\_url} at \texttt{accessed\_at}, or \texttt{archived\_url}) by a check activity.

The record still says nothing about the months a measurement covers. We add that from the Web archive. Let the captures of a source page be $c_1,\ldots,c_n$ in time order, each either listing the address or not. We say that a capture \emph{lists} an address when the address's hexadecimal string occurs in the captured HTML, ignoring case. A month $m=[t_0,t_1)$ is \emph{attested} for a role when the last capture at or before $t_0$ lists the address, the first capture at or after $t_1$ lists it, and no capture in between omits it. Attestation is conservative: a month without captures on both sides is not attested, however likely the address was valid then. It answers a narrow question that a reader can check: did the archived page say, before and after the month, that this address belongs to the issuer?

% ===========================================================================
\section{Data and Collection}
\label{sec:data}

\textbf{Panel and events.} The rwa-liquidity panel covers 16 tokens and 144 asset-months; PAXG could not be measured in any month, which leaves 135. In 43 asset-months, issuer-linked events carry volume. For August 2026 we exported every \texttt{Transfer} event of the 15 measured tokens with the pipeline's own scan and classification (blocks 25,656,293 to 25,878,704, read at block 26,086,416), amounts as exact integers: 4,728 events in 2,067 transactions among 376 addresses.

\textbf{Roles.} The pipeline's registry lists 27 roles: 18 issuer roles for seven tokens and 9 pools for seven tokens. Fifteen issuer roles cite one of four issuer pages: Ondo's address page for OUSG (five roles), Superstate's smart-contract page for USTB (one), Circle's USYC contract page (four) and Midas's smart-contract registry for mTBILL (five)~\cite{ondoaddresses,superstate,circleusyc,midasregistry}. Two issuer roles rest on explorer tags (CANA and CGT), and TBILL's issuer role, the token contract itself, has no recorded source. All nine pools rest on explorer tags.

\textbf{Collection.} On 30 November 2026, between 00:26 and 00:33 UTC, a standard-library script fetched each issuer page, queried the Internet Archive's CDX API for all captures of the page since January 2024~\cite{iacdx}, kept every capture with HTTP status 200 whose content digest differs from the previous capture's, downloaded each such version in its original form, and recorded which registry addresses its HTML contains. It also requested the Etherscan page of each explorer-tagged address and recorded the page title, where Etherscan places the public name tag. The script, its log, the CDX responses and the list of addresses found in every version are released with rwa-lens; the versions themselves stay available from the Internet Archive at the recorded capture times, and the script downloads them again. The live Midas page answered the script with HTTP 403; a co-author confirmed independently in a browser that the page loads and lists all five mTBILL addresses, and the archived versions agree. All four pages render their address tables in the served HTML, so string matching did not depend on executing scripts.

% ===========================================================================
\section{RQ1: Where the Evidence Lives and How It Changes}
\label{sec:rq1}

\subsection{Kinds of evidence}

Of the 18 issuer roles, 10 are on an issuer's current page, 3 are on Ondo's page in a section that marks them as deprecated (with deprecation dates from December 2023 to April 2025, all before the panel window), 2 are known only from archived copies of Circle's page, 2 rest on explorer tags and 1 has no source. The 9 pools all rest on explorer tags. So 15 of the 27 roles are backed by an issuer page, live or archived, and 11 by a third party whose assertion carries no date.

The live check on 30 November confirmed the current issuer pages: Ondo's lists all five OUSG addresses (two current, three in the legacy section), Superstate's lists the USTB address, and Circle's lists its two current tellers and neither of the two earlier ones. Nine of the eleven explorer tags appeared in the Etherscan page title exactly as recorded in the registry; for the remaining two, the fOUSG token and a Uniswap V2 pool, the title carried no tag, and we did not parse the page body, so we cannot say whether the tag was removed or is shown elsewhere.

\subsection{How the issuer pages change}

\begin{figure}[t]
\centering
\includegraphics[width=\textwidth]{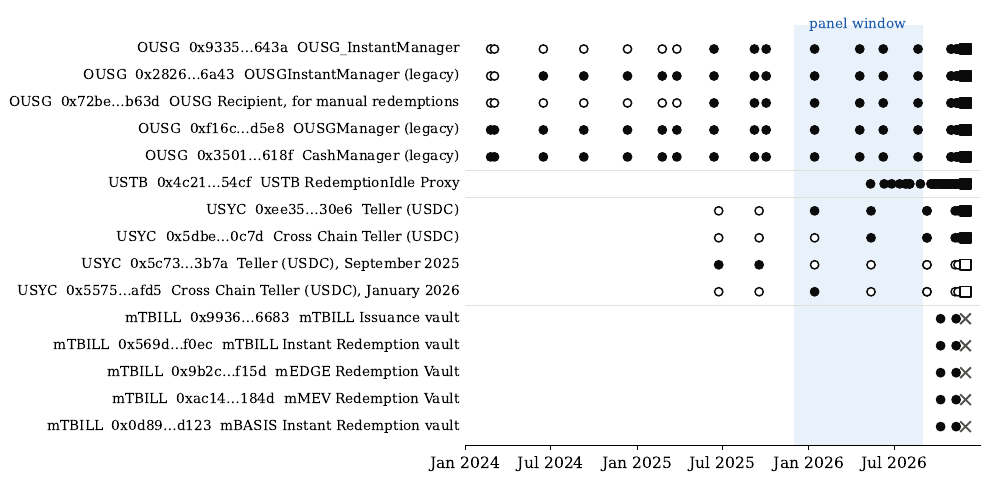}
\Description{A timeline from January 2024 to November 2026 with one row per issuer address, grouped by issuer page. Ondo's two current OUSG contracts appear from June 2025; Circle's USYC page lists a different teller in 2025, January 2026 and from May 2026; Superstate is captured only from May 2026 and Midas only in October and November 2026.}
\caption{Which issuer addresses each archived version of the four issuer pages lists, January 2024 to November 2026. Filled circle: the version's HTML contains the address; hollow circle: it does not. Squares at the right are the live pages on 30 November 2026; a cross marks a live page that refused the automated check (HTTP 403). The shaded band is the panel window.}
\label{fig:timeline}
\end{figure}

The CDX API returned 101 captures of the four pages since January 2024, of which 97 are distinct versions: 19 of Ondo's page, 68 of Superstate's, 8 of Circle's and 2 of Midas's. Figure~\ref{fig:timeline} shows which addresses each version lists.

\textbf{Ondo.} The two oldest legacy contracts appear in every version from February 2024. The legacy instant manager appears from June 2024. The two contracts that are current today, the instant manager and the manual-redemption recipient, first appear in the capture of 13 June 2025 and are absent from the seven earlier captures. Every capture from then on lists all five, so for OUSG the archive supports the registry throughout the panel window.

\textbf{Circle.} The USYC page changed its teller twice. The captures of June and September 2025 list a single teller, \addr{0x5c73\ldots3b7a}. The capture of 13 January 2026 lists a different teller, \addr{0xee35\ldots30e6}, and a cross-chain teller \addr{0x5575\ldots afd5}. From the capture of 13 May 2026 on, the page lists \addr{0xee35\ldots30e6} and a different cross-chain teller, \addr{0x5dbe\ldots0c7d}. The registry therefore needs all four addresses to cover the window, and two of them are documented only by the archive. This is the case that a single access date in November cannot capture: of the two tellers on the live page, one is not documented before January 2026 and the other not before May 2026.

\textbf{Superstate and Midas.} Superstate's page is captured often, but only from 12 May 2026: 68 versions in six months, every one of them listing the USTB redemption contract. Midas's registry has two captures, on 8 October and 10 November 2026, both after the panel window. The current page is the only evidence for mTBILL's roles during the window, and it refuses automated access.

\subsection{Attestation month by month}

\begin{table}[t]
\caption{Months of the panel window (December 2025 to August 2026, nine months) for which Internet Archive captures attest each issuer role documented on an issuer page, with the first and last archived version that lists it.}
\label{tab:attest}
\footnotesize
\begin{tabular}{@{}llllrl@{}}
\toprule
Token & Address & Label & Listed from, to & Months & Live, 30 Nov. \\
\midrule
OUSG & \addr{0x9335\ldots643a} & Instant manager & Jun 2025 -- Nov 2026 & 9 & listed \\
OUSG & \addr{0x72be\ldots b63d} & Manual-redemption recipient & Jun 2025 -- Nov 2026 & 9 & listed \\
OUSG & 3 legacy contracts & Deprecated managers & Feb or Jun 2024 -- Nov 2026 & 9 & listed (legacy) \\
USTB & \addr{0x4c21\ldots 54cf} & Redemption contract & May 2026 -- Nov 2026 & 3 & listed \\
USYC & \addr{0xee35\ldots30e6} & Teller & Jan 2026 -- Nov 2026 & 7 & listed \\
USYC & \addr{0x5dbe\ldots0c7d} & Cross-chain teller & May 2026 -- Nov 2026 & 3 & listed \\
USYC & \addr{0x5c73\ldots3b7a} & Teller, Sep.\ 2025 & Jun 2025 -- Sep 2025 & 0 & not listed \\
USYC & \addr{0x5575\ldots afd5} & Cross-chain teller, Jan.\ 2026 & Jan 2026 only & 0 & not listed \\
mTBILL & 5 vaults & Issuance, redemption vaults & Oct 2026 -- Nov 2026 & 0 & refused (403) \\
\bottomrule
\end{tabular}
\end{table}

Table~\ref{tab:attest} applies the attestation rule. The five OUSG roles are attested in all nine months. The USTB contract is attested from June 2026, the USYC teller from February 2026 and the current cross-chain teller from June 2026. The two earlier USYC tellers and the five mTBILL vaults are attested in no month: the first because the page had already dropped it by the January capture, the second because a single capture lists it, and the vaults because no capture predates October 2026. None of this shows that a role was invalid. It shows how much of the window the public record can vouch for.

At the level of asset-months, issuer-linked events carry volume in 43 of the panel's 135 measured asset-months, in six tokens. In only 14 of them is at least one of the token's issuer roles attested for that month: all nine OUSG months, three USTB months and two USYC months. The other 29 rest on the registry's word and on pages read after the fact. USYC is the clearest case: its largest month of issuer-linked volume is January 2026 (449,270 units), and the only document of the cross-chain teller that the registry adds for that period is the single capture of 13 January. The panel does not record which teller those events touched, so the event files for that month would be needed to settle it.

% ===========================================================================
\section{RQ2: How Much the Figures Depend on the Evidence}
\label{sec:rq2}

To measure the dependence, we reclassified every August 2026 event of the 15 tokens under four issuer lists of increasing strictness, keeping the pipeline's precedence: (P0) the registry as published; (P1) only roles backed by an issuer page, live or archived; (P2) only roles attested by the archive in August 2026; and (P3) no issuer list at all. Creation and destruction do not depend on the list, so only issuer-linked and residual volume move.

\begin{table}[t]
\caption{Residual turnover in August 2026, percent of closing supply, under four evidence policies for the issuer list. The other seven tokens with transfers in August (BUIDL, CANA, CGT, FDIT, STBT, USDM, USYC) had no issuer-linked event and are unchanged under every policy; ZTLN, RCOIN, HLSCOPE and ATT recorded no transfers.}
\label{tab:policy}
\small
\begin{tabular}{@{}lrrrrr>{\raggedright\arraybackslash}p{0.25\textwidth}@{}}
\toprule
& Issuer-linked & P0 & P1 & P2 & P3 & Evidence behind the \\
Token & share of $\Vall$ & registry & issuer page & attested & none & issuer-linked volume \\
\midrule
TBILL  & 22.3\% & 43.85 & 89.65 & 89.65 & 89.65 & no source recorded \\
OUSG   & 41.5\% & 5.63  & 5.63  & 5.63  & 27.56 & issuer's current page, attested \\
USTB   & 10.6\% & 25.29 & 25.29 & 25.29 & 39.28 & issuer's current page, attested \\
mTBILL & 0.05\% & 10.74 & 10.74 & 10.77 & 10.77 & issuer's page, not attested \\
\bottomrule
\end{tabular}
\end{table}

Table~\ref{tab:policy} gives the result. Seven of the eleven tokens with transfers in August have no issuer-linked event and are unaffected. For the other four, the dependence is uneven, and it does not follow the strength of the evidence. The largest change comes from the weakest source. TBILL's only issuer role is the token contract itself, for which the registry records no document; holders send TBILL to the contract, and the contract burns it up to 36 hours later. Under any policy that asks for a Web source, these 16 deposits become residual and TBILL's residual turnover doubles, from 43.9\% to 89.7\% of supply. OUSG and USTB depend on their issuer pages for 22 and 14 points of residual turnover, but those pages are both live and attested for August, so P1 and P2 leave them unchanged. mTBILL's issuer roles carry almost no volume in August, so its lack of attestation costs 0.03 points.

The policies make visible a judgement that the published figure hides. Treating the TBILL contract as the issuer is plausible from its behaviour, and a reader may well accept it. But a reader who sees only ``43.9\%'' cannot know that another 45.8 points of supply were removed on the strength of a role with no source, and a reader who sees only ``5.6\%'' for OUSG cannot know that it rests on a page whose current contracts were first published in June 2025. The companion paper documents the converse case, addresses with no Web evidence at all that behave like redemption infrastructure and therefore stay in the residual~\cite{mafrur2027icbda}; no evidence policy can move those, because there is nothing to cite.

% ===========================================================================
\section{RQ3: rwa-lens, a Visualization Tool a Reader Can Check}
\label{sec:system}

rwa-lens publishes the panel, the event files and the evidence on one page, and is built so that nothing on the page has to be taken on trust. We set four goals.

\begin{description}
\item[G1 Traceable.] Every figure links to the rule that produced it, the events it sums and the evidence for each address role it uses.
\item[G2 Recomputable.] A reader can rerun the computation on the published files without installing anything.
\item[G3 Portable and archivable.] Nothing has to be installed and no server computes anything: the tool runs in the reader's browser, so it can be hosted on any Web server and captured by a Web archive together with its data.
\item[G4 Dated.] Every role shows its kind of evidence, its source, the date of the last check and its archive history.
\end{description}

\subsection{Architecture}

The tool is a single HTML page with about 1,400 lines of JavaScript for the views and 275 lines for verification, a style sheet and a data directory. It has no external dependencies, and every computation, the verification included, runs in the reader's browser. A Python package builds the data from the pipeline's outputs: it takes every category from the pipeline's own classification function, joins the evidence records and writes one JSON bundle; a second script copies the event files, joins the Internet Archive history to the records and writes a manifest of SHA-256 hashes for every file under the data directory. A GitHub Actions workflow rebuilds the data from the committed sources on every push and deploys the tool to GitHub Pages. The whole tool is 1.6\,MB, of which the 15 event files of August 2026 are 1.06\,MB. Its address and that of its source are given under Data and Code Availability at the end of the paper.

\subsection{Views}

\begin{figure}[t]
\centering
\includegraphics[width=\textwidth]{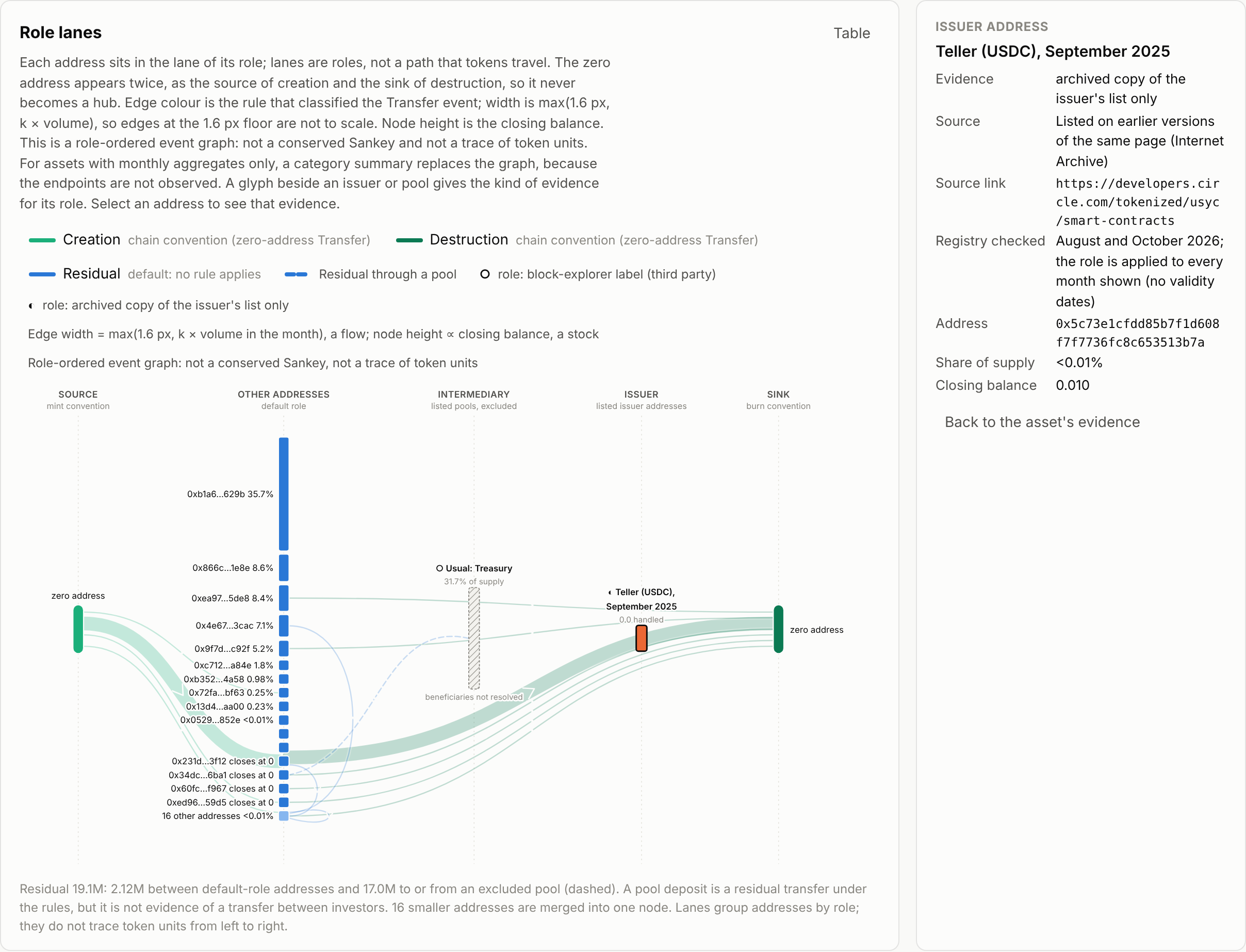}
\Description{Role lanes for USYC in August 2026 with the issuer lane holding a single node, the September 2025 teller, selected. A side panel shows its evidence: an archived copy of the issuer's list only, the Circle page as source, and the note that the registry has no validity dates.}
\caption{Role lanes for USYC, August 2026, as drawn by rwa-lens, with the issuer address selected. The only issuer node is the teller listed by Circle in 2025, which holds 0.01 units and recorded no event in the month; the half-filled glyph marks a role known only from an archived copy of the issuer's page. The side panel shows the pipeline's own justification, which applies the role to every month; the registry section (Figure~\ref{fig:site}a) adds the archive history.}
\label{fig:lanes}
\end{figure}

The page opens with all tokens for a chosen month, recorded against residual turnover. Selecting a token shows four coordinated views described in the companion paper~\cite{mafrur2027icbda}: role lanes, in which every address sits in the lane of its role and the zero address is split into a mint source and a burn sink (Figure~\ref{fig:lanes} shows USYC); a ladder that removes one rule category at a time; a coverage view of address balances; and the token's months. Every chart has a table equivalent. Two sections are specific to the Web evidence and to verification.

\begin{figure}[t]
\centering
\begin{subfigure}{\textwidth}\centering\includegraphics[width=0.92\textwidth]{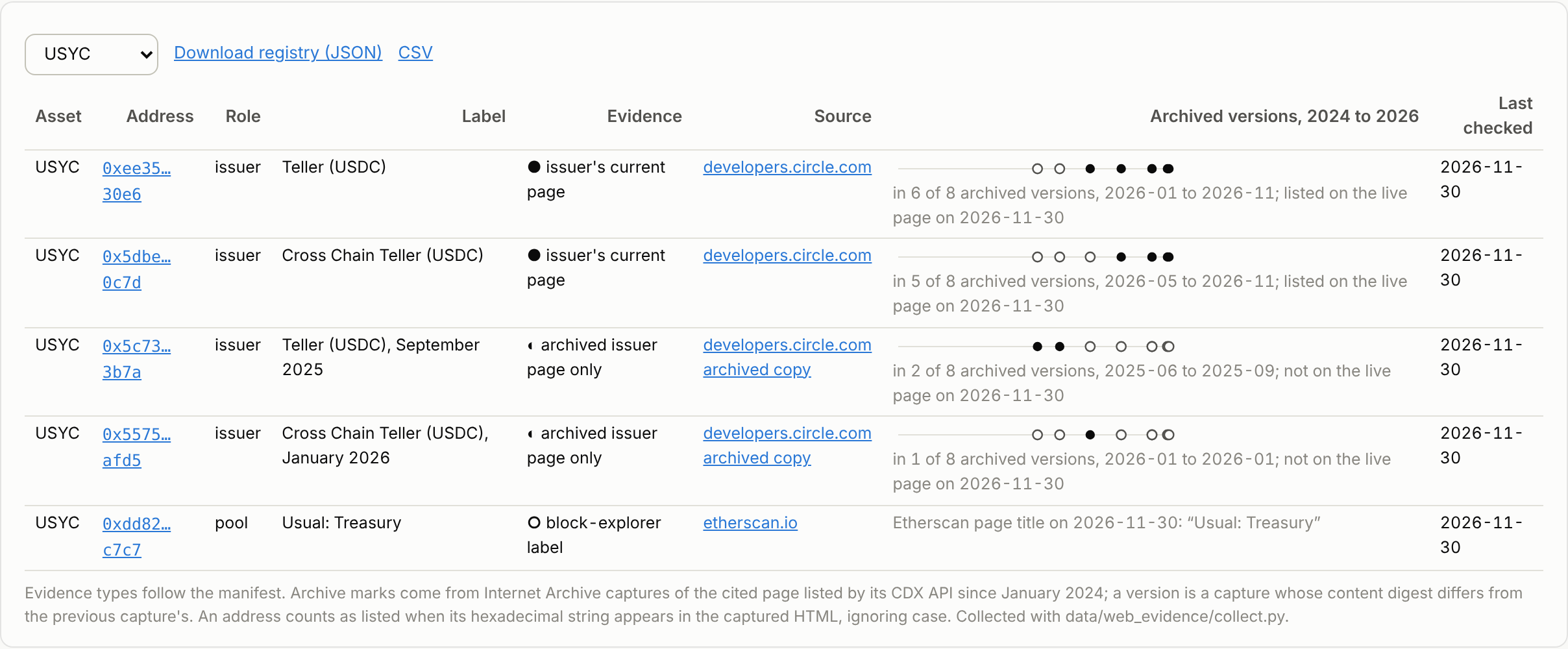}\caption{Evidence registry, filtered to USYC.}\end{subfigure}\\[4pt]
\begin{subfigure}{\textwidth}\centering\includegraphics[width=0.92\textwidth]{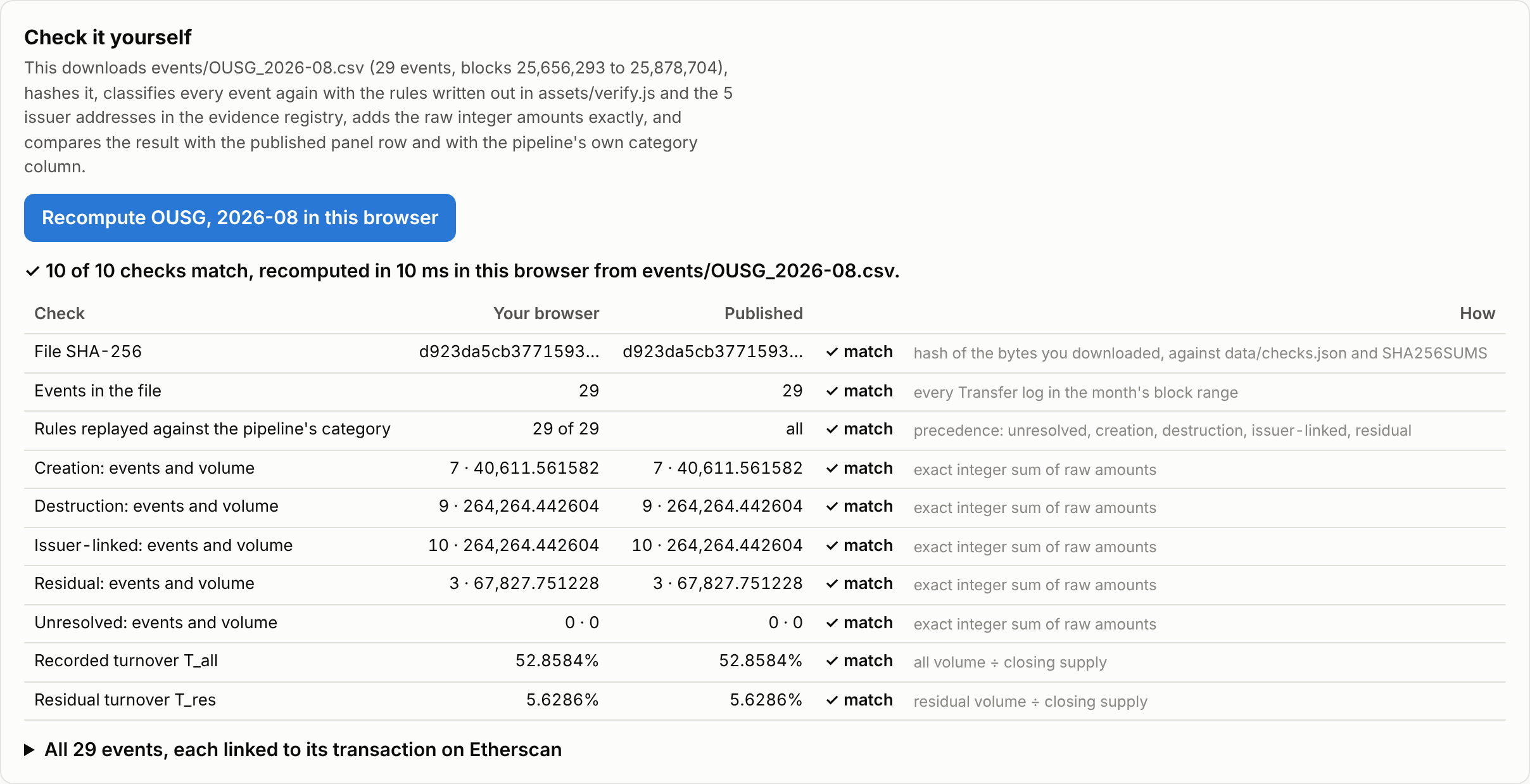}\caption{Check it yourself, OUSG, August 2026, after the reader pressed the button.}\end{subfigure}
\Description{Two screenshots of rwa-lens: a table of address roles with their evidence and a strip of archived versions, and a table of checks with columns for the browser's result and the published value, all marked as matching.}
\caption{The two sections of rwa-lens that expose the Web evidence and let a reader recompute the figures.}
\label{fig:site}
\end{figure}

\textbf{Evidence registry (G1, G4).} A table lists all 27 roles with their kind of evidence, the label the source gives, links to the source and its archived copy, the date of the last check and, for roles documented on an issuer page, a strip of the page's archived versions with a filled mark for each version that lists the address (Figure~\ref{fig:site}a). The strip is the per-address row of Figure~\ref{fig:timeline}, so a reader can see at a glance that USYC's September 2025 teller disappears from the page in January 2026. The registry can be downloaded as JSON or CSV.

\textbf{Check it yourself (G2).} For every asset-month with an event file, a button downloads the file, computes its SHA-256 hash with the browser's Web Crypto interface, classifies every event again with the precedence rules written out in a separate script and the issuer addresses from the registry, sums the raw integer amounts exactly with arbitrary-precision integers, and compares the result with the published panel row and with the pipeline's own category column (Figure~\ref{fig:site}b). Below the table, every event is listed with links to its transaction and addresses on Etherscan, so a reader can leave rwa-lens and inspect any event on the chain.

\textbf{Links and state.} The selected token and month are kept in the URL fragment, so any view can be cited by its link. Because the data are served next to the page and computed in the browser, an archive capture of a link preserves the view together with the data it was computed from.

% ===========================================================================
\section{Evaluation}
\label{sec:eval}

\subsection{Reproducibility of the figures}

We checked the published figures in four independent ways.

\textbf{Replays of the pipeline.} On 10 November 2026 a rerun of the pipeline for August 2026 against a public node reproduced the panel row of 14 of the 15 measured tokens; the node refused the log queries for USDM. On 30 November 2026 we exported every event of all 15 tokens from the pipeline's scan. For every token, the event count and the exact volume in every category equal the panel's row, USDM included, so all 15 measured tokens reproduce at the level of single events.

\textbf{Recomputation in the browser.} We ran the check for each of the 15 asset-months in a headless Chromium browser. All checks matched for every token: ten checks for the eleven tokens with events and eight for the four without. Each recomputation took 10 to 26\,ms, including the download from a local server.

\textbf{Recomputation outside the browser.} A test suite of 78 tests recomputes the same figures in Python without reusing the pipeline's code, checks the hashes against the manifest, checks that the archive history in the registry matches the collected versions, and loads every view in a headless browser.

\textbf{A second reader.} One author, who did not write the code, checked the figures of this paper against the panel by hand and found them consistent. The same author confirmed in a browser the two archived Circle captures and the live Midas registry, which the automated collection could not open.

\subsection{What rwa-lens makes checkable}

\begin{table}[t]
\caption{What a reader can check for each kind of claim, and how.}
\label{tab:checkable}
\small
\begin{tabular}{@{}p{0.27\textwidth}p{0.33\textwidth}p{0.32\textwidth}@{}}
\toprule
Claim & In rwa-lens & Outside rwa-lens \\
\midrule
A category count or volume & Recompute from the event file in the browser & Transaction links to Etherscan \\
A turnover figure & Recomputed with the same file and the panel's supply & Panel CSV in the repository \\
An address is the issuer's & Evidence record with source, check date and status & Source and archived-copy links \\
The role held during month $m$ & Archive strip; attestation in the registry JSON & Internet Archive captures, CDX query in the script \\
The file is the published one & SHA-256 in the browser against the manifest & \texttt{SHA256SUMS} in the repository \\
\bottomrule
\end{tabular}
\end{table}

Table~\ref{tab:checkable} summarizes the checks available to a reader. Two limits remain. The supply used as the denominator comes from the panel and is not recomputed in the browser, because closing supply needs the token's full transfer history; the repository rebuilds it for OUSG and USYC from 2,214 and 43,959 events. And the check confirms that the published events are classified and summed correctly. It cannot confirm that the event files are complete, which requires an Ethereum node; the transaction links and the block range on the page give the reader what they need to test that with any node.

\subsection{Accessibility and limits of the interface}

Every chart has a table, marks are keyboard-focusable, the category colours were checked for colour-vision-deficiency separation, and evidence is never encoded by colour alone. We have not tested the tool with screen-reader users, and we have not run a study with analysts; both are needed before claims about usability can be made.

% ===========================================================================
\section{Discussion}
\label{sec:discussion}

\textbf{For measurement.} An issuer list is a time series, and should be stored as one. The registry behind the panel was correct in the sense that each address was once documented by its issuer, but a reader in November 2026 who opens the cited Circle page finds two of the four tellers missing, and one who opens Midas's page from a script is refused. Validity dates, archived copies and a per-month attestation cost little to record at the time of measurement and are hard to reconstruct later. Where no capture exists, an analyst can create one with the Internet Archive's on-demand capture at the time of the check, as legal scholars recommend for citations~\cite{zittrain2014}.

\textbf{For issuers.} Issuer pages are written for integrators who need today's addresses. A machine-readable list with a first-valid and last-valid date for each contract, kept at a stable URL, would make the history explicit and remove the need to infer it from archive captures. Ondo's legacy section with deprecation dates comes closest among the four pages we studied.

\textbf{For Web archiving.} The four pages are captured very unevenly: Superstate's 68 times in six months, Midas's twice. Small documentation pages that carry financial facts are a natural target for focused archiving, in the way that legal and scholarly citations became one~\cite{klein2014,zittrain2014}.

\textbf{Limitations.} The study covers one pipeline, 16 tokens, four issuer pages and, at the event level, one month. Attestation by string matching would miss an address rendered by client-side scripts or written in a different form; the four pages served their tables in HTML, but other pages may not. Attestation is conservative by design and says nothing about months without captures. Explorer tags were checked only through page titles. The event-level policy analysis uses August 2026, a month in which the two tokens whose issuer-linked volume rests on issuer pages, OUSG and USTB, are both attested; other months, such as USYC's January 2026, may depend more heavily on roles documented only in the archive.

% ===========================================================================
\section{Conclusion}

The issuer lists that turn on-chain events into liquidity figures for tokenized assets come from Web pages that change during the period they describe. For the panel we studied, the documented tellers of one fund changed twice in nine months, the current contracts of another first appear in June 2025, and the Internet Archive vouches for only 14 of the 43 asset-months in which issuer roles carry volume. The figures depend on this evidence unevenly, and the largest single effect in August 2026 comes from a role with no source at all. rwa-lens records the evidence for every role with its source, kind, check date and archive history, and lets any reader recompute the figures from the published events in a browser; for all 15 measured tokens the recomputation matches the panel exactly. We hope that figures about tokenized markets will increasingly be published together with dated evidence for their labels and with the files needed to check them.

\section*{Data and Code Availability}

rwa-lens is available at \siteurl. Its source code, together with everything needed to rebuild the figures of this paper, is at \repourl, under the MIT licence. The repository contains the rwa-liquidity panel, the 15 event files of August 2026, the evidence records of all 27 address roles, the Internet Archive capture lists and the addresses found in every archived version, the collection and export scripts, the scripts that compute the attestation, the evidence policies and the figures, and the test suite. A link to any view of the tool records the selected token and month, so a figure in this paper can be opened directly, for example \url{https://rischanlab.github.io/rwa-lens/\#asset=OUSG&month=2026-08}. The rwa-liquidity pipeline is available at \url{https://github.com/Atytmr07/rwa-liquidity}.

\begin{acks}
We thank the maintainers of the Internet Archive, whose captures made the history of the issuer pages recoverable. We used Claude (Anthropic) as an assistant in this work: to help with the research, including data collection and analysis, to help build and test the rwa-lens software, and to correct grammatical errors in the text. The authors checked all of its output and take full responsibility for the content of this paper, the software and the data.
\end{acks}

\bibliographystyle{ACM-Reference-Format}
\bibliography{references}

\end{document}